\documentclass[
    aip,
    apl,
    reprint,
    superscriptaddress,
    amsmath,
    amssymb
]{revtex4-2}

\usepackage[utf8]{inputenc}
\usepackage[T1]{fontenc}
\usepackage{mathptmx} 
\usepackage{graphicx}
\usepackage{etoolbox}

\makeatletter
\patchcmd{\frontmatter@@indent}
  {\advance\leftskip.5in\relax}
  {}{}{}

\patchcmd{\frontmatter@RRAP@format}
  {\advance\leftskip.5in\relax}
  {}{}{}

\patchcmd{\adjust@abstractwidth}
  {\advance\leftskip.5in\relax}
  {}{}{}
\makeatother

\newcommand{\affTechnion}{Solid State Institute and Faculty of Electrical and Computer Engineering, Technion--Israel Institute of Technology, Haifa 32000, Israel}

\newcommand{\affJuelich}{Ernst Ruska-Centre for Microscopy and Spectroscopy with Electrons, Forschungszentrum J\"ulich GmbH, 52425 J\"ulich, Germany}

\newcommand{\affTelAviv}{School of Physics and Astronomy, Tel Aviv University, Tel Aviv 6139001, Israel}

\newcommand{\affHopkins}{Department of Materials Science and Engineering, Johns Hopkins University, Baltimore, Maryland 21218, USA}

\newcommand{\affStanford}{Department of Physics, Stanford University, Stanford, California 94305, USA}

\begin{document}

\title{Quantitative mapping of light-induced charge redistribution by differential electron holography}

\author{Walter J. Schaap}
\thanks{These authors contributed equally to this work.}
\affiliation{\affTechnion}
\affiliation{\affJuelich}

\author{Michael Schnedler}
\thanks{These authors contributed equally to this work.}
\affiliation{\affJuelich}

\author{Janghyun Jo}
\thanks{These authors contributed equally to this work.}
\affiliation{\affJuelich}

\author{Arthur Niedermayr}
\thanks{These authors contributed equally to this work.}
\affiliation{\affTechnion}

\author{Rotem Elimelech}
\affiliation{\affTechnion}

\author{\\Michael Yannai}
\affiliation{\affTechnion}

\author{Raphael Dahan}
\affiliation{\affTechnion}

\author{Charlotte Vogt}
\affiliation{\affTechnion}

\author{Stewart A. Koppell}
\affiliation{\affHopkins}

\author{Mark A. Kasevich}
\affiliation{\affStanford}

\author{Amir H. Tavabi}
\email{a.tavabi@fz-juelich.de}
\affiliation{\affJuelich}

\author{\\Rafal E. Dunin-Borkowski}
\affiliation{\affJuelich}

\author{Yonatan Israel}
\email{yonisrael@tauex.tau.ac.il}
\affiliation{\affTelAviv}

\author{Ido Kaminer}
\affiliation{\affTechnion}

\begin{abstract}

The function of semiconductor devices is governed by how charge redistributes within them during operation, yet this redistribution remains hard to visualize and characterize quantitatively.
Here, we present differential electron holography, which employs continuous-wave illumination as a differential contrast mechanism to map charge redistribution.
Through it, we expose local imperfections in device functionality, 
providing information otherwise hidden in conventional phase imaging.
We demonstrate this concept by subtracting laser-off from laser-on off-axis holography phase maps of an ultrathin Pt/Ti/SiO$_2$/Si metal--oxide--semiconductor junction. 
The subtraction removes the static structural contributions that dominate the electron phase and isolates the light-induced charge redistribution. 
We find that the light-induced change in charge scales sublinearly with laser power, 
and expose a dipolar charge feature near a contact corner that persists across all laser powers, increases with power, and has no counterpart at the other corners. 
Three-dimensional drift--diffusion simulations capture the magnitude and spatial extent of the measured response, consistent with light-induced modulation of an incompletely screened junction potential extending into vacuum. 
These results establish differential electron holography as a quantitative probe of hard-to-access functional properties in transmission electron microscopy. More broadly, using light as a controlled perturbation provides a general route to functional contrast in electron microscopy, applicable from semiconductor devices to catalysts.

\end{abstract}

\maketitle

\section{Introduction}

Controlling charge redistribution in nanoscale materials and devices is central to converting light into useful electrical and chemical responses. Built-in fields promote charge separation in photocatalysts for solar-driven fuel production and pollutant degradation \cite{ref01_Guo2019,ref_02_Yu2024}.
In photovoltaics, internal fields arising from ferroelectric polarization can drive charge separation without a conventional junction \cite{ref03_Frye2023,ref04_Mistewicz2019}, while light-modulated resistive switching in photoactive memristors is being explored for low-power neuromorphic computing and memory \cite{ref05_Mehonic2017,ref06_Wang2022}. Quantitatively mapping how illumination redistributes charge is therefore essential for understanding and designing these materials and devices.

At the nanoscale, off-axis electron holography provides a means to quantitatively map electrostatic potentials with high spatial resolution. The technique has been used extensively to measure the potential step across p--n junctions, from which built-in potentials and dopant distributions are inferred \cite{ref08_McCartney1994,ref09_Twitchett2004,ref11_Cooper2009,ref12_TwitchettHarrison2007,ref10_McCartney2019}, including in three dimensions \cite{ref12_TwitchettHarrison2007}. Electron holography has also mapped potentials in device structures such as deep-submicron CMOS devices \cite{ref14_Gribelyuk2002} and transistors \cite{ref15_Ikarashi2008,ref16_DuninBorkowski2005}. In \textit{in situ} measurements, the device state is typically controlled by electrical biasing, as demonstrated for p--n junctions \cite{ref09_Twitchett2004}, LEDs \cite{ref17_Liu2012}, and nanowires \cite{ref18_DenHertog2017}. Recent advances even employed time-resolved measurements using interference gating to image nanosecond switching of a p--n diode \cite{ref13_Wagner2025}.

Beyond electrical biasing, light provides additional tuning knobs for electron microscopy.
Laser pulse excitation of the cathode has enabled ultrafast electron microscopy \cite{ref19_Lobastov2005,ref20_Zewail2010,ref21_Arbouet2018} 
and dynamic electron microscopy \cite{ref45_LaGrange2008}. Laser fields also enable control of the electron wavefunction \cite{ref24_ChiritaMihaila2025,ref25_Feist2015,ref26_Tsesses2023}, promising ultrafast switching of electron phase masks \cite{ref46_Madan2022} and coherent amplification in electron imaging \cite{ref32_Bucher2024}.
More akin to electrical biasing, light can also exert direct influence on the specimen, as in photon-induced near-field electron microscopy (PINEM) \cite{ref27_Barwick2009,ref_GarciaDeAbajo2010,ref29_Park2010,ref30_Gaida2023,ref31_Kurman2021,ref32_Bucher2024}, which probes the near fields of charge oscillating with the optical cycle \cite{ref47_Madan2019,ref48_Nabben2023,Gaida2024,ref32_Bucher2024}. 
Light excitation can also redistribute charge in the specimen by other mechanisms. 
For example, charge-dynamics electron microscopy detects light-induced charge dynamics in semiconductors through electron energy exchange with the transient terahertz fields they generate \cite{ref34_Yannai2023}. 
Such approaches target rapidly evolving fields, usually under pulsed excitation---relying primarily on the direct \textit{inelastic} coupling between electrons and optical or terahertz fields.

Fundamentally different mechanisms can allow \textit{elastic} electron coupling to probe the effect of light fields---even without ultrafast pulsed operation. 
A pioneering effort has employed off-axis electron holography under \textit{in situ} illumination to 
visualize the photovoltaic effect as a light-induced change of the junction potential in a GaAs solar cell \cite{ref37_Anada2020}.
Following works investigated photoinduced charge redistribution in photocatalytic nanoparticles \cite{ref35_Haluai2023}, and correlated illumination-induced increases in conductivity with reduced electron-beam-induced charging in oxide nanoparticles using off-axis electron holography \cite{ref36_Haluai2025}. 
Similarly relying on elastic phase contrast, defocus-based Lorentz imaging has further quantified photoemission-induced charging of metal nanostructures by fitting image simulations to femtosecond-illuminated micrographs \cite{ref44_Weber2024}. 
These studies demonstrate that optical excitation produces measurable electron phase contrast, but treat the photoresponse itself as the subject of investigation. Yet light above the bandgap generates carriers in any semiconductor junction, regardless of what the device was designed for, and can thus serve as a contact-free stimulus analogous to \textit{in situ} biasing. Using such a stimulus to \textbf{map device function quantitatively} remains challenging, especially because subtle junction-potential changes are masked in conventional phase imaging by static contributions from thickness and mean inner potential.

Here, we introduce optical excitation as a source of functional contrast in transmission electron microscopy:
we use the differential response to a controlled optical perturbation as an additional observable to distinguish regions that are structurally alike but electronically different. We implement this concept as laser-assisted differential off-axis electron holography, and establish it as a method for quantitatively mapping charge redistribution, which we demonstrate on an ultrathin metal--oxide--semiconductor (MOS) junction. 
Subtracting laser-off from laser-on phase maps reveals a pronounced, power-dependent phase response across the micrometer-scale junction. 
The resulting differential maps isolate subtle light-induced electrostatic changes, allowing us to quantify the change in projected charge density and resolve where and how the junction responds to illumination, for example identifying a dipolar feature near a contact corner that persists across the power series. 
Three-dimensional drift--diffusion simulations capture the magnitude and spatial extent of the measured response. These results establish optical excitation as a differential contrast mechanism that complements electrical biasing, extending phase-sensitive electron microscopy toward functional imaging of electronic states with high spatial resolution. Potential applications range from semiconductor electronics to heterogeneous catalysis, where interfacial charge transfer and variations in electronic structure could give rise to distinct, excitation-dependent contrast.

\begin{figure}[t]
    \centering
    \includegraphics[width=\linewidth,trim={1.6cm 5.75cm 14.4cm 0.1cm},clip]{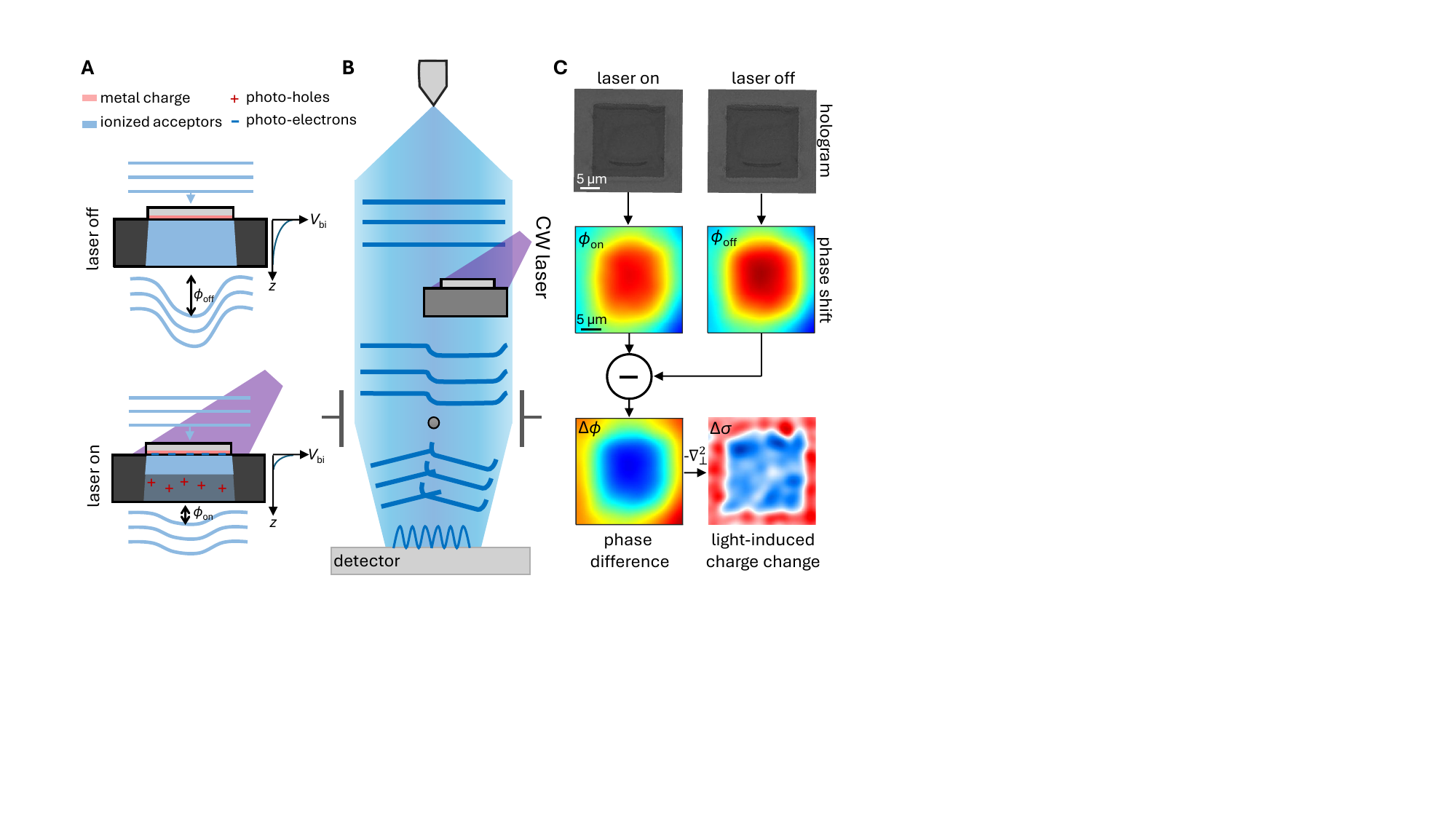}
    \caption{\textbf{Differential electron holography: mapping light-induced charge redistribution.}
    \textbf{(A)} Schematic of the metal--oxide--semiconductor junction under laser-off and laser-on conditions. Illumination generates photocarriers, redistributes charge, and modifies the built-in potential, which in turn changes the electron phase shift.
    \textbf{(B)} Experimental configuration for continuous-wave laser-assisted off-axis electron holography, in which the electron wave interacts with the illuminated junction before interference at the detector.
    \textbf{(C)} Laser-on and laser-off holograms are reconstructed to obtain the phase maps $\phi_{\mathrm{on}}$ and $\phi_{\mathrm{off}}$. Subtraction yields the light-induced phase difference $\Delta\phi$, from which the projected charge-density change $\Delta\sigma$ is calculated using Eq.~(\ref{eq:projected_charge}). Images in C are illustrative examples.}
    \label{fig:concept}
\end{figure}

\section{Results}

\subsection{Measurement principle}

Figure~\ref{fig:concept} summarizes the measurement principle and experimental configuration. The electron phase $\phi(x,y)$ is proportional to the electrostatic potential $V(x,y,z)$ projected along the electron-beam direction $z$:

\begin{equation}
    \phi(x,y)
    =
    C_E \int V(x,y,z)\,dz,
    \label{eq:phase_projection}
\end{equation}

where $C_E = 6.53 \times 10^6~\mathrm{rad\,V^{-1}\,m^{-1}}$ is the interaction constant for 300-keV electrons. Light-induced changes in the electrostatic potential therefore produce a corresponding change in the measured electron phase.

In off-axis electron holography, the object wave that passes through the specimen interferes with a reference wave in vacuum, encoding the electron phase in the recorded hologram (Fig.~\ref{fig:concept}B) \cite{ref38_DuninBorkowski2019}. Reconstructing holograms acquired under laser-on and laser-off conditions yields the phase maps $\phi_{\mathrm{on}}(x,y)$ and $\phi_{\mathrm{off}}(x,y)$. Their difference,
\begin{equation}
    \Delta\phi(x,y)
    =
    \phi_{\mathrm{on}}(x,y)
    -
    \phi_{\mathrm{off}}(x,y),
    \label{eq:differential_phase}
\end{equation}
isolates the light-induced change in the projected electrostatic potential. Static contributions, such as those from the mean inner potential, cancel in the differential phase, provided that the specimen geometry and composition remain unchanged between measurements.

Following Beleggia \textit{et al.} \cite{ref39_Beleggia2011}, the transverse Laplacian of the differential phase yields the corresponding effective projected charge-density change:
\begin{equation}
    \Delta\sigma(x,y)
    =
    -\frac{\epsilon_0}{C_E}
    \nabla_{\perp}^{2}\Delta\phi(x,y),
    \label{eq:projected_charge}
\end{equation}
where $\epsilon_0$ is the vacuum permittivity. Here, $\Delta\sigma=\Delta\sigma_{\mathrm{free}}+\Delta\sigma_{\mathrm{bound}}$ denotes the light-induced change in the total projected charge density, which may include contributions from mobile carriers, ionized dopants, metal or interface charge, trapped charge, and volume or surface polarization charge. A brief derivation is provided in Supplementary Material S1.

\subsection{Quantitative mapping of light-induced charge redistribution}

\begin{figure*}[!t]
    \centering
    \includegraphics[width=\textwidth,trim={0.01cm 5.6cm 11cm 0.01cm},clip]{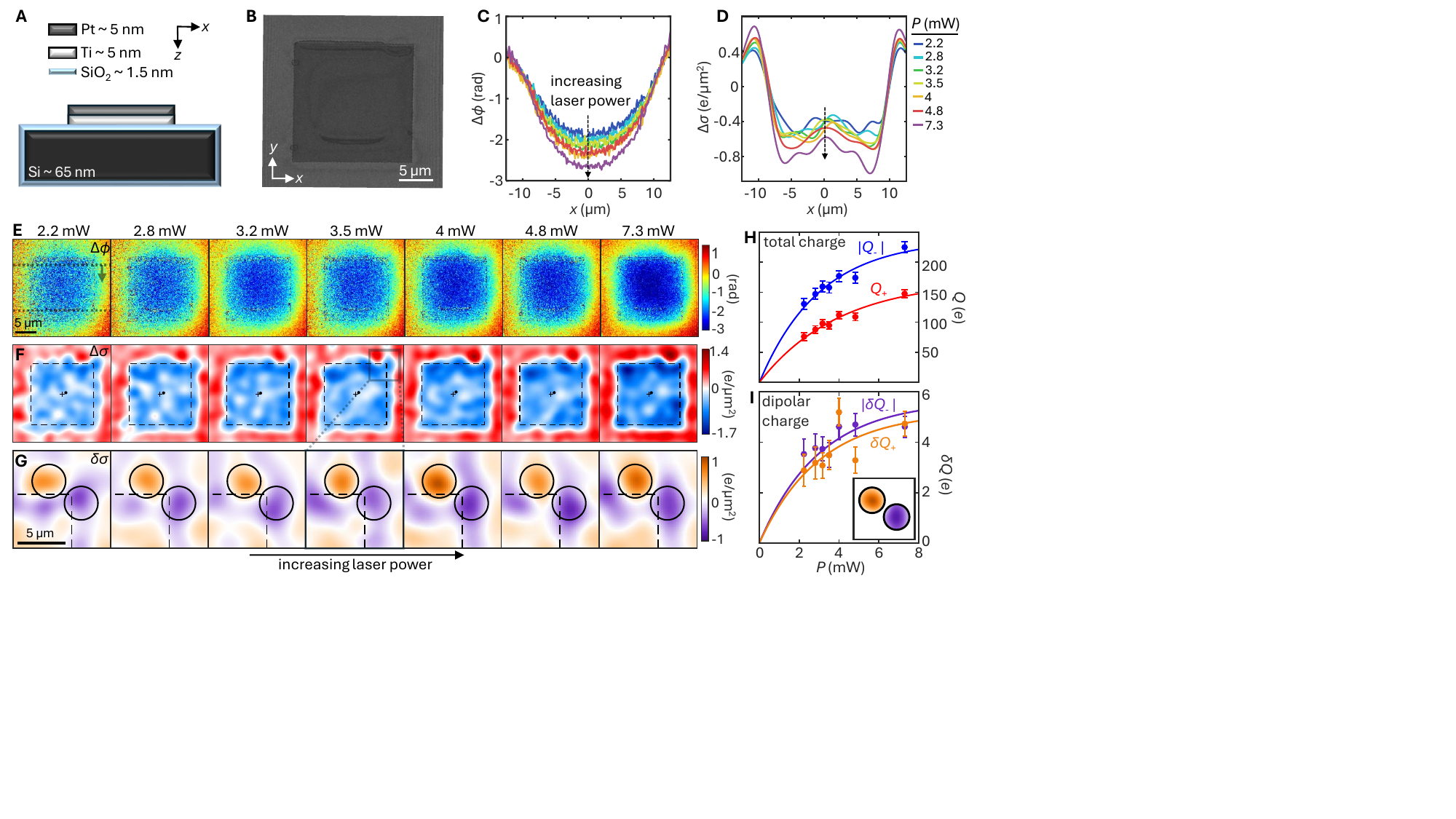}
    \caption{\textbf{Quantitative mapping of light-induced charge redistribution in an ultrathin MOS junction.}
    \textbf{(A)} MOS device geometry and material stack.
    \textbf{(B)} Representative off-axis electron hologram.
    \textbf{(C,D)} Line profiles of the differential phase $\Delta\phi$ and projected charge-density change $\Delta\sigma$ along $x$, averaged over $-6.9~\mu\mathrm{m} \leq y \leq 6.9~\mu\mathrm{m}$ to improve signal-to-noise (dotted lines in E,F). The $\Delta\phi$ profiles are offset to zero at $x=-12.4~\mu\mathrm{m}$ (Supplementary Material S3).
    \textbf{(E,F)} Differential phase maps and corresponding projected charge-density maps for increasing nominal laser power. The charge-density maps are calculated with Eq.~(\ref{eq:projected_charge}) after Gaussian smoothing of each phase map with width $w$ (Supplementary Material S2 B). The dashed square in F outlines the contact edges, the plus sign its center, and the dots mark the negative-charge centroids. The smaller square in the 3.5-mW map marks the region shown in G.
    \textbf{(G)} Residual charge density $\delta\sigma$ near the upper-right corner of the contact for increasing laser power (see Supplementary Material S4). Circles of $1.75~\mu\mathrm{m}$ radius mark the positive (orange) and negative (purple) poles of the dipolar feature. Dashed lines mark the contact edges.
    \textbf{(H)} Integrated charge magnitudes $|Q_-|$ (blue) and $Q_+$ (red) as a function of laser power. Lines show simulation-informed fits of a saturating power dependence. Error bars are created from scatter about the fits (Supplementary Material S3 B).
    \textbf{(I)} Residual charge magnitudes $|\delta Q_-|$ (purple) and $\delta Q_+$ (orange) of the two poles, integrated over the circles in G. Lines show the fit of $|Q_-|$ scaled to each pole. Error bars are determined from propagated phase noise (Supplementary Material S4). The inset shows $\delta\sigma$ within the circles, averaged over all laser powers.}
    \label{fig:power_response}
\end{figure*}

To map how the response varies with illumination, we recorded holograms at nominal laser powers from $P_{\min}=2.2$ to $P_{\max}=7.3$~mW (Methods). Figure~\ref{fig:power_response}A shows the specimen geometry: an approximately 65-nm-thick p-type silicon membrane covered by approximately 1.5~nm of SiO$_2$, 5~nm of titanium, and 5~nm of platinum. The metal layers define a square contact with side length $L=16.5~\mu\mathrm{m}$. The representative hologram in Fig.~\ref{fig:power_response}B shows fringe contrast across an unusually wide field of view of approximately $30~\mu\mathrm{m}$, capturing the complete contact in a single hologram.

Figure~\ref{fig:power_response}E shows the differential phase maps at increasing laser power, and Fig.~\ref{fig:power_response}C shows the corresponding line profiles. 
The phase response extends across the junction region, and its magnitude increases systematically with power: at the contact center, $|\Delta\phi|$ increases from approximately $1.9~\mathrm{rad}$ at $P_{\min}$ to $2.6~\mathrm{rad}$ at $P_{\max}$, demonstrating a pronounced light-induced change in the projected electrostatic potential.

Applying Eq.~(\ref{eq:projected_charge}) to the differential phase maps provides the projected charge-density maps (Fig.~\ref{fig:power_response}F) and line profiles (Fig.~\ref{fig:power_response}D). They show that $\Delta\sigma$ is predominantly negative in and closely around the contact area and positive further outside. To quantify the charge redistribution, we separately integrate the regions with $\Delta\sigma<0$ and $\Delta\sigma>0$, defining the charge magnitudes $|Q_-|$ and $Q_+$, respectively. Both increase systematically with laser power (Fig.~\ref{fig:power_response}H). The uncertainties are the scatter of the charges about the saturating power dependence (Supplementary Material S3 B). The two contributions do not balance because part of the positive charge lies outside the field of view.

There is a fundamental trade-off between noise suppression and the ability to quantify small features of local charge fluctuations. 
For small smoothing widths $w$, noise dominates the integrated charge response. We select $w$ to be the smallest value at which the noise reduces far enough to stabilize the global charge response (Supplementary Material S2 B), thereby minimizing the risk of oversmoothing. 
At this width, local fluctuations can still arise from either phase noise or real sample inhomogeneity.

To separate the two, we use the fact that real features persist across the power series while noise does not (Supplementary Material S4).
For a benchmark, we create a reference map, $\Delta \sigma_\text{sym}$, by averaging over the eight symmetry operations of the square contact and subtract it from each map to obtain the residual $\delta\sigma = \Delta \sigma - \Delta \sigma_\text{sym}$ (Fig.~\ref{fig:power_response}G). 
The two largest residuals, one positive and one negative, persist at all laser powers. They form a dipolar feature near the upper-right corner of the contact (smaller square in Fig.~\ref{fig:power_response}F), next to a bubble-like feature in the hologram (Fig.~\ref{fig:power_response}B). 
We analyze this feature and its dependence on laser power by integrating the residual over a disk of $1.75~\mu\mathrm{m}$ radius around each pole. Consistent with its dipole nature, the integrated charge in each circle is comparable (Fig.~\ref{fig:power_response}I). 
The equivalent regions at the other three corners show no such feature at any laser power. Differential holography thus resolves spatially localized variations in the light-induced response that a single phase map does not reveal.

We further quantify the spatial redistribution of the negative charge density using its charge-weighted centroid (dots in Fig.~\ref{fig:power_response}F). At all laser powers, the centroids lie $(0.87\pm0.09)~\mu\mathrm{m}$ from the center of the metal contact, displaced toward its upper-right corner. This points to the upper-right corner as the main departure from an otherwise symmetric response. Their mean pairwise distance of $(0.18\pm0.08)~\mu\mathrm{m}$ implies that increasing the laser power scales the light-induced charge redistribution without shifting it.

\section{Discussion}
A striking feature of these results is the magnitude of the response. A 65-nm-thick membrane produces a differential phase of up to 2.6~rad, whereas complete suppression of the built-in potential within the silicon would change the phase by at most $\phi_{\mathrm{off,Si}}\approx C_E(W_{\mathrm{Si}}-W_{\mathrm{Ti}})\,t_{\mathrm{Si}}/e\approx0.3~\mathrm{rad}$, where $W$ denotes the work function. Changes of the potential within the silicon therefore cannot account for the measured contrast.

\begin{figure}[!t]
    \centering
    \includegraphics[width=\linewidth,trim={0.01cm 8.5cm 21.5cm 0.01cm},clip]{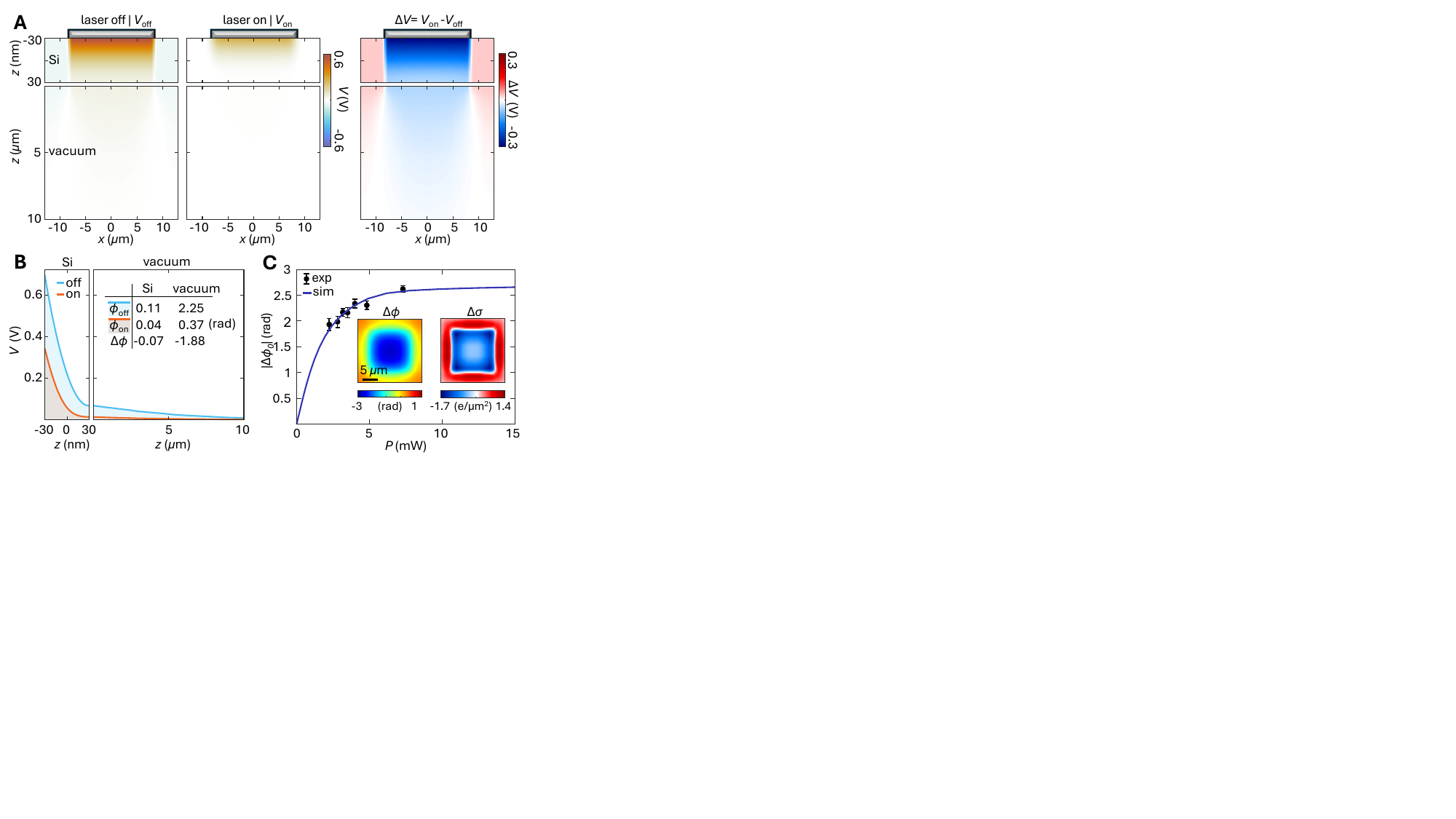}
    \caption{\textbf{
    Enhanced phase signal in differential electron holography: light-induced modulation of the vacuum potential.}
    \textbf{(A)} Electrostatic potential in the central cross-section ($y=0$) under laser-off and laser-on conditions, and the resulting difference $\Delta V=V_{\mathrm{on}}-V_{\mathrm{off}}$. The silicon and vacuum regions are plotted on different vertical scales.
    \textbf{(B)} Central potential profiles $V(0,0,z)$ within the silicon and the vacuum, with the corresponding projected phase contributions. The two regions are plotted on different horizontal scales. The differential phase is dominated by the light-induced reduction of the extended vacuum potential, present across $\sim10~\mu\mathrm{m}$. The table lists the projected phase of the silicon and the vacuum at the contact center.
    \textbf{(C)} Magnitude of the center-to-edge phase difference $|\Delta\phi_0|$ as a function of laser power, from simulation (blue line) and experiment (black dots). Error bars show the phase noise of each map, propagated by Monte Carlo (Supplementary Material S3 A). The insets show the simulated $\Delta\phi$ and $\Delta\sigma$ maps at 7.3~mW over the field of view of Fig.~\ref{fig:power_response}, processed as the experimental maps with Gaussian smoothing of $w=1.39~\mu\mathrm{m}$. Integrated over this field of view, the simulation gives $|Q_-|=235\,e$ and $Q_+=196\,e$ at 7.3~mW, compared with the measured $(225\pm9)\,e$ and $(147\pm6)\,e$.}
    \label{fig:simulation}
\end{figure}

To identify the underlying mechanism, we performed three-dimensional drift--diffusion simulations of an idealized Ti--Si Schottky junction, including photogeneration, bulk and surface Shockley--Read--Hall recombination, and charge exchange with the grounded membrane edges (Methods). Because the depletion width is comparable to the membrane thickness, small deviations in thickness or doping decide whether the junction potential is fully screened within the silicon. 
At the nominal doping and thickness, the depletion width of approximately 55~nm lies within the membrane. For a slightly lower doping and a thickness at the lower end of the specified range (Methods), the depletion width exceeds the thickness: the silicon beneath the contact is fully depleted, and the junction potential extends beyond the rear surface into the vacuum (Fig.~\ref{fig:simulation}A). Without mobile carriers to screen it, the potential there decays over the micrometer-scale lateral dimensions of the contact rather than over tens of nanometers as in the silicon. It extends approximately $10~\mu\mathrm{m}$ and imprints a large phase shift on the electron.

Illumination reduces this potential through enhanced screening from the photoinduced charge carriers, which are separated by the junction field (Fig.~\ref{fig:concept}A). In the dark, the positive metal charge is balanced by ionized acceptors in the depleted silicon. Because the depletion region extends slightly beyond the contact edge, this balance is imperfect: the projected charge is slightly positive under the contact and slightly negative just outside it. This residual imbalance is the source of the extended potential in the vacuum. Under illumination, the built-in field drives photoexcited electrons into the metal, partly neutralizing its positive charge, while holes are repelled from the interface and refill the depletion region from the opposite side of the membrane, reducing the built-in potential. 
Illumination therefore does not create net charge but reduces the projected charge imbalance along the electron-beam path. This yields negative $\Delta\sigma$ within and slightly beyond the contact area, positive $\Delta\sigma$ further outside, and largest magnitudes near the perimeter where the projected cancellation is weakest (Fig.~\ref{fig:power_response}D).

Because light-enhanced screening weakens the source of the extended vacuum potential, its main effect on the electron phase occurs in the vacuum. 
Along the central axis (Fig.~\ref{fig:simulation}B), approximately $96\%$ of the simulated differential phase originates in vacuum, even though the underlying change occurs within the junction. Since the vacuum is charge-free, the Laplacian in Eq.~(\ref{eq:projected_charge}) nevertheless recovers the source charge in the device. The simulations also capture the magnitude and increase of the measured center-to-edge phase difference $|\Delta\phi_0|$ (Fig.~\ref{fig:simulation}C) when about 9\% of the nominal laser power generates carriers in the silicon (Methods). The decreasing slope at higher power indicates that the junction potential approaches complete screening. The simulated $\Delta\phi$ and $\Delta\sigma$ maps (insets), smoothed and averaged as the experimental maps, show the same broad phase response and perimeter-dominated charge redistribution. 
The simulated $|Q_-|$ agrees with the measured value to within 5\%, whereas the simulated $Q_+$ exceeds it by about one third.

Other effects may contribute to the differential response. The electron beam also generates carriers, but at a far lower rate. At the dose rate used (Methods), each 300-keV electron deposits approximately 20~eV, corresponding to approximately $10^{18}~\mathrm{cm^{-3}\,s^{-1}}$, about seven orders of magnitude below the photogeneration rate at the nominal laser power.

Beam-induced charging, which under illumination can change the measured potential of oxide nanoparticles \cite{ref36_Haluai2025}, is unlikely to contribute. In electron holography of semiconductor devices, charging originates mainly from insulating layers and is suppressed when the specimen is conductively connected \cite{ref_McCartney2005,ref16_DuninBorkowski2005}.
Here, the p-type silicon membrane ($\rho\approx0.1$--$0.15~\Omega\,\mathrm{cm}$) is grounded at its edges, so positive charge left by secondary-electron emission is rapidly drained to ground through its majority-hole conductivity. The only insulator is the 1.5-nm native oxide, which lies between the metal and the silicon and is thin enough for direct tunneling, so it cannot retain charge independently of them. The floating metal electrode therefore exchanges charge with the silicon through the junction, limiting its charging. We thus expect any beam-induced charging to be small and largely cancel in $\Delta\phi$.

Taken together, the agreement in sign, magnitude, spatial extent, and power dependence identifies light-enhanced screening of a junction potential that extends into the vacuum as a physically consistent explanation of the measurements. While the model neglects the oxide and Pt layers, the simplifications do not affect this conclusion. The oxide allows direct tunneling, so the junction behaves as a Schottky contact, and the Pt lies on the Ti and does not significantly influence the barrier. Because light-enhanced screening requires only above-gap absorption and a built-in field, both present in any semiconductor junction, illumination acts as a contact-free bias that modulates the junction potential without electrical connections.

Beyond this global response, the dipolar feature near the upper-right corner of the contact most likely reflects a local modification of the junction. Its position next to the bubble-like feature in the hologram suggests partial delamination of the contact, although a variation in membrane thickness or local work function, or defects that enhance recombination or trapping, cannot be excluded. Identifying its origin requires correlative structural analysis, to allow structure and functionality to be mapped in the same instrument. Such correlative measurements could then be matched by numerical models that go beyond laterally uniform junctions. Nonetheless, its persistence across the power series and its absence at the other corners (Supplementary Material S4) show that differential holography resolves such local variations.

More generally, the differential phase can be viewed as a spatially resolved measure of the electronic response to a controlled perturbation. Whereas conventional phase imaging captures the projected electrostatic potential of a material in a given state, differential acquisition additionally probes how that state responds to external excitation. This introduces a complementary dimension of contrast that can separate local electronic environments indistinguishable in conventional phase imaging.

\section{Conclusion and Outlook}

We demonstrate differential off-axis electron holography as a method for quantitatively mapping light-induced charge redistribution. Applied to an ultrathin MOS junction, the differential phase isolates the light-induced electrostatic response from static structural and mean-inner-potential contributions and yields the projected charge-density change. The integrated charge magnitudes increase sublinearly with laser power while the spatial distribution remains stable. A dipolar charge feature near one contact corner persists across the power series and is not present at the other corners, showing that the method can locate variations in junction functionality that device-averaged measurements cannot resolve. Three-dimensional drift--diffusion simulations reproduce the sign, magnitude, spatial extent, and power dependence of the global response, which arises from light-enhanced screening of a junction potential that extends into the vacuum.

A central finding is that approximately $96\%$ of the simulated differential phase originates in the vacuum rather than in the silicon. When the depletion width approaches the membrane thickness, the junction potential is no longer confined to the device, and its stray field dominates the phase, amplifying the signal more than twentyfold relative to that from within the silicon. Such contributions must be considered when interpreting phase imaging of ultrathin devices, although the Laplacian of the phase still recovers the source charge within the device. For extensions toward nanoscale chemical functionality, exploiting this signal enhancement while retaining spatial localization and chemical specificity will be an important challenge, requiring a quantitative understanding of the relationship between the measured differential phase, its underlying charge sources, and the selectivity of the optical excitation.

The long-range elastic response studied here contrasts with the inelastic coupling that underlies most light-based electron microscopy. In PINEM, the electron exchanges energy with optical near fields that are confined to within a fraction of a wavelength of the surface and average to zero over the optical cycle \cite{ref27_Barwick2009,ref_GarciaDeAbajo2010,ref29_Park2010}. Light-induced charge dynamics form an intermediate regime, with fields that extend farther than optical near fields but vary in time. The terahertz near fields of photocarriers exchange energy with the electron inelastically \cite{ref34_Yannai2023}, whereas the fields of photoemitted electron clouds can deflect and lens the beam \cite{ref33_Zandi2020}. In the case studied here, the optical field leaves no direct trace on the electron. Light acts only through the carriers it generates, and the phase records how these carriers screen the junction potential over micrometer distances.

Time-resolved differential measurements could confirm the screening mechanism independently, because the candidate processes act on different time scales. Charge separation across the membrane occurs within picoseconds, and the photovoltage builds up within hundreds of nanoseconds, whereas photothermal effects and specimen charging typically evolve over microseconds or longer. Time-resolved electron holography already reaches 25-ns resolution \cite{ref13_Wagner2025}, sufficient to separate these contributions under modulated illumination, and ultrafast transmission electron microscopy \cite{ref21_Arbouet2018} could resolve the charge separation itself. The electron dose rate, which scales beam-induced charging, provides an additional control parameter.

The approach is not limited to holography or photoactive devices. Differential acquisition could isolate functional changes from static structural and mean-inner-potential contributions in other phase-sensitive techniques, such as 4D-STEM and ptychography. Moreover, optical excitation can provide an independent contrast mechanism for investigating chemical functionality. In heterogeneous catalysis, for example, local variations in adsorbate–surface interactions, interfacial charge transfer, and electronic structure at metal–support interfaces \cite{Vogt2022} may give rise to distinct responses to optical excitation, as shown in plasmonic photocatalysis \cite{Linic2011,Christopher2011,Tian2005}.
Wavelength-selective differential imaging could offer a route toward disentangling these contributions from the underlying structural contrast, particularly when combined with control over the chemical environment and complementary measurements of catalytic function. Together with the temporal dimension discussed above, this could enable spatiotemporal spectroscopy of local physicochemical environments.

Finally, the observed phase modulation suggests an optically tunable semiconductor phase plate \cite{Koppell2024patent}. Unlike light-based phase plates, which rely on direct interaction between the electron and an intense optical field \cite{ref22_Schwartz2019,ref23_Turnbaugh2021}, such a device would modulate the phase through the electrostatic response of the junction. Because this phase arises mainly from the long-range stray field, its spatial profile is largely set by the device geometry. Pulsed excitation synchronized with the electron beam could make the phase plate switchable, and structured illumination could shape its profile. Realizing such a device would require efficient electron transmission, uniform and reversible modulation, and minimal charging and inelastic scattering. The phase shifts measured here exceed the $\pi/2$ required for Zernike phase contrast, which motivates further development.

\section{Methods}
We used a metal--oxide--semiconductor (MOS) junction fabricated by Norcada. The device consisted of a single-crystal boron-doped (p-type) silicon membrane with a nominal acceptor concentration of $N_{\mathrm{A}}=3\times10^{17}~\mathrm{cm}^{-3}$ and a thickness of $t=65\pm5~\mathrm{nm}$. A square Ti/Pt metallic film, consisting of $5~\mathrm{nm}$ titanium and $5~\mathrm{nm}$ platinum, with a side length of $L=16.5~\mu\mathrm{m}$, was deposited on the silicon (Fig.~\ref{fig:power_response}A). A native $\mathrm{SiO_2}$ layer with a thickness of approximately $1.5~\mathrm{nm}$ separated the Ti from the Si. This oxide is thin enough for direct tunneling, so the junction behaves electrically as a Schottky contact. To optimize the electron's interaction with the internal potential, the doping concentration and silicon thickness were designed such that the depletion width was comparable to the membrane thickness.

Experiments were carried out in an FEI Titan G2 60--300 HOLO transmission electron microscope operated in Lorentz mode at $300~\mathrm{kV}$ and equipped with an electrostatic biprism and a laser-injection port for \textit{in situ} optical excitation. Off-axis electron holograms were recorded over a field of view of approximately $30\times30~\mu\mathrm{m}^{2}$, with a fringe spacing of approximately $91~\mathrm{nm}$. Each hologram was acquired with an exposure time of $4~\mathrm{s}$ using a Gatan K2 Summit direct electron detector, at a dose rate of $0.016~\mathrm{e^{-}\,nm^{-2}\,s^{-1}}$.

Phase reconstruction was performed using standard Fourier-transform methods. After Fourier transformation of each hologram, a single sideband was isolated and inverse-transformed to retrieve the complex electron wavefunction. Because no reliable vacuum reference region was available within the field of view, only phase-difference maps $\Delta\phi$ were analyzed. Phase-unwrapping artifacts were removed using post-processing routines (Supplementary Material S2 A). One of eight acquisitions, recorded at 6.5~mW, failed the phase-quality criterion and was excluded.

Optical excitation was provided by a continuous-wave laser with a wavelength of $405~\mathrm{nm}$ and nominal powers between $2.2$ and $7.3$~mW, coupled into the microscope through a side port. The laser spot size and alignment at the sample plane were not independently calibrated. Consequently, the absolute optical intensity at the sample could not be determined, and only the total optical power coupled into the microscope column was measured.

Drift--diffusion simulations were performed with the COMSOL Multiphysics Semiconductor Module on one quarter of the device, exploiting its fourfold symmetry (Supplementary Material S5). The junction was modeled as an ideal Schottky contact (metal work function $4.33$~eV) on a p-type silicon membrane with a thickness of 60~nm, the lower bound of the specified range, and $N_{\mathrm{A}}=2.3\times10^{17}~\mathrm{cm}^{-3}$, close to the nominal value. The thin Pt and SiO$_2$ layers were neglected. The surrounding vacuum was included explicitly, so that the potential extending beyond the membrane contributes to the projected phase. The lateral edges of the membrane were grounded through an ohmic contact with a specific contact resistivity of $5\times10^{-3}~\Omega\,\mathrm{cm}^{2}$, of the order of the bulk resistivity ($\approx0.1~\Omega\,\mathrm{cm}$) times the $\approx500$-$\mu\mathrm{m}$ path to the supporting frame. Recombination comprised bulk Shockley--Read--Hall ($\tau_n=\tau_p=100~\mu\mathrm{s}$) and direct ($4\times10^{-14}~\mathrm{cm^{3}\,s^{-1}}$) terms, and Shockley--Read--Hall surface recombination with a velocity of $10^{5}~\mathrm{cm\,s^{-1}}$, consistent with values measured for bare, low-resistivity silicon \cite{ref_Mackel2003}. Illumination was represented by a photogeneration term with Beer--Lambert
absorption from the contact side ($\alpha=8\times10^{4}~\mathrm{cm}^{-1}$ at
405~nm) and a Gaussian lateral profile ($1/e^{2}$ radius
$50~\mu\mathrm{m}$), ramped linearly in a time-dependent study. We
compared the simulated phase amplitudes with all seven measured values to determine the generation that corresponds to each laser power. The best agreement is reached when the generation at 7.3~mW is about 9\% (8.3--9.1\%) of that expected for the full nominal power. We attribute this difference to losses that the nominal values do not include, such as reflection at the silicon surface, reflections at the mirrors along the optical path, clipping of the beam, and imperfect overlap between the laser spot and the contact. At the fitted times, the generation changes by less than 1\% within the bulk carrier lifetime, so the simulated states are quasi-static.

\begin{acknowledgments}
This research is funded by the European Union- ERC COG, QinPINEM, Project Number 101125662. This research is also funded in part by the Gordon and Betty Moore Foundation, through Grant GBMF11473, and the Flagship research project QUBIT by the Helen Diller Quantum Center at the Technion.
The MOS junction was developed in the group of Mark Kasevich as part of the Gordon and Betty Moore Foundation grant 11475.
\end{acknowledgments}

\section*{References}
\bibliography{References}

\end{document}